\ifdefined\XeTeXversion\else\pdfoutput=1\fi

\documentclass[10pt,a4paper]{article}
\usepackage[left=18mm,right=18mm,top=18mm,bottom=20mm]{geometry}
\usepackage{amsmath,amssymb}
\usepackage{graphicx,booktabs,tabularx,array}
\usepackage{caption,dblfloatfix,placeins}
\usepackage[hidelinks]{hyperref}
\usepackage{xurl}
\renewcommand{\footnoterule}{\kern-3pt\hrule width\columnwidth\kern2.6pt}
\makeatletter
\renewcommand\section{\@startsection{section}{1}{\z@}{-9pt plus -2pt minus -2pt}{4pt plus 1pt minus 1pt}{\normalfont\large\bfseries}}
\renewcommand\subsection{\@startsection{subsection}{2}{\z@}{-7pt plus -2pt minus -1pt}{3pt plus 1pt minus 1pt}{\normalfont\fontsize{10.5}{12.5}\selectfont\bfseries}}
\renewcommand\subsubsection{\@startsection{subsubsection}{3}{\z@}{-5pt plus -1pt minus -1pt}{2pt plus 1pt minus 1pt}{\normalfont\normalsize\bfseries}}
\makeatother
\AtBeginDocument{\setlength{\abovedisplayskip}{6pt plus 2pt minus 2pt}\setlength{\belowdisplayskip}{6pt plus 2pt minus 2pt}\setlength{\abovedisplayshortskip}{3pt plus 1pt}\setlength{\belowdisplayshortskip}{5pt plus 1pt minus 1pt}}
\usepackage[utf8]{inputenc}
\usepackage[T1]{fontenc}
\usepackage{tgtermes}
\usepackage{tgcursor}
\makeatletter
\newif\ifpaper@balancefinal
\newbox\paper@balancebox
\newbox\paper@balanceright
\newcommand{\balancefinalpage}{\global\paper@balancefinaltrue}
\let\paper@outputdblcol\@outputdblcol
\def\@outputdblcol{%
  \ifpaper@balancefinal\if@firstcolumn\else
    \begingroup
    \vbadness=10000\splittopskip=\topskip
    \setbox\paper@balancebox=\vbox{\unvbox\@leftcolumn\unskip\unskip\unpenalty\unskip}
    \setbox\paper@balanceright=\vbox{\unvbox\@outputbox\unskip\unskip\unpenalty\unskip}
    \setbox\paper@balancebox=\vbox{\unvbox\paper@balancebox\unvbox\paper@balanceright}
    \@tempdima=\ht\paper@balancebox\advance\@tempdima by\dp\paper@balancebox
    \divide\@tempdima by 2
    \setbox\paper@balanceright=\vsplit\paper@balancebox to\@tempdima
    \global\setbox\@leftcolumn=\vbox to\@colht{\unvbox\paper@balanceright\vfil}
    \global\setbox\@outputbox=\vbox to\@colht{\unvbox\paper@balancebox\vfil}
    \endgroup\global\paper@balancefinalfalse
  \fi\fi\paper@outputdblcol}
\makeatother
\title{eTorch-QNN: An Open and Extendable Low-Bit LLM Deployment Framework with ExecuTorch and QNN on Qualcomm NPUs}
\author{Runjing Song\textsuperscript{1,$\dagger$}, Mengxiao Liu\textsuperscript{1,$\dagger$}, Jiapeng Tang\textsuperscript{1,$\dagger$}, Junfeng Bao\textsuperscript{1}, Bohao Xing\textsuperscript{1}, Ping Wu\textsuperscript{1}, Yueping Wang\textsuperscript{2}\\Mingliang Ji\textsuperscript{2}, Zhihui Xing\textsuperscript{2}, Yuzhuo Liu\textsuperscript{2}, Qiang Tang\textsuperscript{2}, Kuizhi Mei\textsuperscript{1,*}, Chengjun Li\textsuperscript{2,*}}
\date{}
\hypersetup{pdftitle={eTorch-QNN: An Open and Extendable Low-Bit LLM Deployment Framework with ExecuTorch and QNN on Qualcomm NPUs}}
\begin{document}
\twocolumn[
\begin{center}
{\Large\bfseries eTorch-QNN: An Open and Extendable Low-Bit LLM Deployment Framework with ExecuTorch and QNN on Qualcomm NPUs\par}
\vspace{6pt}
{\normalsize Runjing Song\textsuperscript{1,$\dagger$}, Mengxiao Liu\textsuperscript{1,$\dagger$}, Jiapeng Tang\textsuperscript{1,$\dagger$}, Junfeng Bao\textsuperscript{1}, Bohao Xing\textsuperscript{1}, Ping Wu\textsuperscript{1}, Yueping Wang\textsuperscript{2}\\[2pt]Mingliang Ji\textsuperscript{2}, Zhihui Xing\textsuperscript{2}, Yuzhuo Liu\textsuperscript{2}, Qiang Tang\textsuperscript{2}, Kuizhi Mei\textsuperscript{1,*}, Chengjun Li\textsuperscript{2,*}\par}
\vspace{3pt}
{\small \textsuperscript{1} Institute of Artificial Intelligence and Robotics, Xi'an Jiaotong University\\[1pt]\textsuperscript{2} Shanghai ZEEKR Blue New Energy Technology Co., Ltd.\par}
\end{center}
\vspace{2pt}
\noindent\begin{minipage}{\textwidth}\small
\textbf{Abstract.}\quad Deploying large language models on smartphones and automotive NPUs is bounded by memory capacity and decoding bandwidth, yet existing Qualcomm toolchains remain rigid toward emerging architectures and external quantized formats. We present eTorch-QNN, an open and extendable low-bit deployment framework built on ExecuTorch and QNN. Through reusable weight-loading, graph-compilation, and custom-operator interfaces, it executes external GPTQ W4 and GGUF FP8 weights directly in compressed form via hardware-matched kernels: an HVX W4 lookup path with INT16 butterfly table construction and integer groupwise restoration, and a hybrid HVX/HMX FP8 path with activation-side block scaling and continuous accumulation. For long-context static graphs, eTorch-QNN combines projection fusion, aligned KV8 attention rewrites, and runtime switching across weight-sharing multi-capacity candidate graphs, while unified visual-prefix and layer-specific state interfaces support multimodal backbones and isolated multi-core concurrency. On Qualcomm SA8797 at static context capacity 4096 (CL4096), W4A16 Qwen3-1.7B decoding reaches 51.83--55.32 tokens/s (single-process) and 186.47--197.88 tokens/s (four-process) across 128--2048 output tokens, outperforming Genie with and without native KV optimization by up to 11.0\%/30.4\% and 24.2\%/28.6\%. For Qwen3.5-0.8B image--text inference (CL512), our FP8 path improves decoding throughput by 6.7\% over native QNN FP16 at comparable accuracy. By decoupling frontend model integration from low-bit kernel execution, eTorch-QNN enables efficient on-device decoding and concurrent multi-task deployment across multiple model ecosystems.
\end{minipage}
\vspace{14pt}
]
\begingroup
\makeatletter
\long\def\@makefntext#1{\noindent\raggedright#1}
\makeatother
\renewcommand{\thefootnote}{}
\footnotetext[0]{\textsuperscript{$\dagger$} Equal contribution.\par\noindent \textsuperscript{*} Corresponding authors.\par\noindent Runjing Song, Mengxiao Liu, Jiapeng Tang, Junfeng Bao, Bohao Xing, Ping Wu, and Kuizhi Mei are with the Institute of Artificial Intelligence and Robotics, Xi'an Jiaotong University, Xi'an, China (e-mail: songrunjing@stu.xjtu.edu.cn; liu\_mengxiao@stu.xjtu.edu.cn; tangjiapeng0215@stu.xjtu.edu.cn; yuzrw123@stu.xjtu.edu.cn; 2221313151@stu.xjtu.edu.cn; pingwu@stu.xjtu.edu.cn; meikuizhi@mail.xjtu.edu.cn).\par\noindent Yueping Wang, Mingliang Ji, Zhihui Xing, Yuzhuo Liu, Qiang Tang, and Chengjun Li are with Shanghai ZEEKR Blue New Energy Technology Co., Ltd., Shanghai, China (e-mail: Yueping.Wang@zeekrlife.com; Shuo.Wen@Geely.com; Zhihui.Xing@zeekrlife.com; Yuzhuo.Liu@zeekrlife.com; Qiang.Tang2@zeekrlife.com; Burt.Lee@zeekrlife.com).}
\endgroup
\section*{1 Introduction}

Deploying modern language and multimodal models on smartphones and automotive terminals faces two coupled hardware bottlenecks~\cite{awq}: memory capacity limits model storage, and memory bandwidth limits repeated weight reads during token generation. Quantization methods such as GPTQ and AWQ shrink model footprints via low-bit integer weights, while FP8 offers a low-precision floating-point alternative~\cite{gptq,awq,fp8_formats}. Keeping pace with evolving model architectures and quantization formats requires a deployment stack that imports external quantized checkpoints and executes compressed weights directly on device hardware.

On Qualcomm NPUs, Genie provides a vendor-supported workflow covering model conversion, compiled artifacts, and runtime configuration~\cite{qualcomm_genie_deployment}, but new architectures and external quantized weights must fit its supported conversion flows and operator interfaces. llama.cpp offers an open GGUF ecosystem with CPU, GPU, and Hexagon NPU backends~\cite{gguf,llamacpp_snapdragon}, yet its NPU path remains constrained by operator coverage, tensor types and shapes, and SDK configurations~\cite{llamacpp_snapdragon,llamacpp_operations}. Efficiently deploying external quantized models on Qualcomm NPUs therefore requires coordinated weight-format integration, graph compilation, runtime management, and hardware-matched kernels.

To address these challenges, we present eTorch-QNN, an open and extendable deployment framework that extends ExecuTorch's model-export and runtime interfaces while using QNN as the device execution backend~\cite{executorch_qnn}. In this workflow, ExecuTorch exports a PyTorch model into a static computation graph for offline QNN compilation. Through parameter import and custom operator integration, eTorch-QNN supports two widely used weight formats: GPTQ four-bit (W4) weights for lookup-based Linear computation, and GGUF FP8 weights for block-scaled matrix computation. Both paths keep weights in compressed form and run custom Linear operators together with native QNN operations. Shared model-export and execution interfaces organize weight representations, device kernels, and model input and state handling into one reusable workflow. As a result, different models whose Linear layers match the required weight formats and dimensions can directly reuse these optimized paths. We use Qwen models as deployment examples to evaluate eTorch-QNN on Qualcomm NPUs.

Achieving high execution efficiency also requires matching compressed weights to the NPU's hardware units. Single-token decoding consists mainly of matrix--vector operations with very limited weight reuse, which makes it difficult to offset format conversion, scale application, and weight-access overhead~\cite{tman}. Lookup-based methods such as T-MAC and T-MAN use bit patterns in compressed weights to avoid expanding weights to floating point at runtime~\cite{tmac,tman}. Building on this idea, we optimize W4 lookup-table (LUT) construction and numerical restoration for vector execution on Hexagon Vector Extensions (HVX). For FP8 weights, we design a matrix-computation path that operates directly on compressed weights using both HVX and Hexagon Matrix Extensions (HMX). Each operator matches its computation to its weight format, reducing conversion and intermediate processing overhead.

As the static context capacity grows, attention introduces additional overhead. In fixed-capacity QNN graphs, matrix dimensions are fixed at compile time, so shorter valid histories do not reduce operator shapes. Lowering key-value (KV) cache precision reduces state storage, but full-capacity intermediate data preparation and per-head execution remain expensive. To reduce these costs, we reorganize static KV8 attention dataflow and add multi-capacity candidate graph switching while preserving full-sequence normalization and the attention definition (Section 6.2). This graph-level optimization complements our compressed Linear operators within the same framework.

Runtime execution must also manage model inputs and states across generation steps. Multimodal prefill combines visual and text embeddings, while decoding reads and updates each layer's states at every step. We extend runtime input and layer-specific state interfaces to support different input modalities and layer state types, passing states from prefill to continued decoding for both text and image--text models. Furthermore, because automotive systems often handle multiple inference requests concurrently, eTorch-QNN isolates per-process inputs and states so that independent model replicas can run on separate NPU cores.

We evaluate eTorch-QNN on the SA8797 automotive platform using Qwen3-1.7B~\cite{qwen3} and Qwen3.5-0.8B~\cite{qwen35}, comparing decoding performance against Genie. For Qwen3-1.7B (W4A16) at a static context capacity of 4096 (CL4096), eTorch-QNN outperforms Genie both with and without native KV optimization across 128--2048 generated tokens. Single-process throughput improves by up to 11.0\% and 30.4\%, while four-process aggregate throughput rises by up to 24.2\% and 28.6\%. For Qwen3.5-0.8B image--text inference, our FP8 path increases decoding throughput by 6.7\% over native QNN FP16 Linear. Under 2:2 mixed-model concurrency across four NPU cores at CL4096, eTorch-QNN further delivers 10.0\% and 37.4\% higher aggregate Qwen3-1.7B decoding throughput than Genie with and without native KV optimization, respectively.

Our contributions are threefold:

\begin{itemize}
\item \textbf{Framework extension.} We build an open and extendable deployment framework using ExecuTorch and QNN. Through parameter-import, model-export, and custom-operator interfaces, it supports external quantized ecosystems including GPTQ W4 and GGUF FP8. It keeps parameters in compressed form and maps each weight representation to its corresponding optimized device path within one deployment workflow.
\item \textbf{Runtime restructuring.} We extend model-input, layer-specific state, and execution interfaces to link prefill and continued decoding across text and image--text models. These interfaces adapt to different layer state types and enable cross-core execution of independent replicas for concurrent multi-task inference, allowing both low-bit paths to share the same runtime architecture.
\item \textbf{Computation optimization.} We co-design optimized HVX W4 lookup and HMX/HVX FP8 Linear kernels with graph-level projection fusion and long-context static attention optimizations, including multi-capacity candidate switching. Combined with our runtime extensions, these optimizations deliver consistent decoding speedups over Genie across single-request and multi-core concurrent deployments.

\end{itemize}
\section*{2 Background and Problem Analysis}

\subsection*{2.1 Model, Representation, and Deployment Scope}

Given $X\in\mathbb{R}^{M\times K}$ and $W\in\mathbb{R}^{N\times K}$, a Linear layer computes $Y=XW^\top$. Prefill processes multiple input tokens in parallel and reuses each weight matrix across rows. In contrast, single-request decoding runs at $M=1$ and reads the projection matrix at every step with minimal reuse. As a result, the costs of format conversion and numerical restoration recur across input positions and output channels.

The low-bit operators depend solely on weight format, activation type, and aligned matrix dimensions. We use Qwen3-1.7B and Qwen3.5-0.8B as concrete deployment instances throughout the paper.

GPTQ represents groupwise affine weights as
\[
\widehat W_{n,k}=s_{n,g(k)}\bigl(q_{n,k}-z_{n,g(k)}\bigr),
\]
where $n$ is the output channel, $k$ is the input position, $g(k)$ identifies the weight group, and $s$ and $z$ denote the group scale and decoded zero point. Our lookup path targets symmetric four-bit quantization with contiguous groups of 128 weights along the input dimension, where $g(k)=\lfloor k/128\rfloor$ and $z=8$. Integer codes $q\in\{0,\ldots,15\}$ therefore represent centered weights $q-8$. Because weight groups within the same output channel may have different scales, each group must be restored separately.

LUT Linear uses FP16 inputs and outputs, INT16 lookup tables, and INT32 bit-plane reduction and groupwise integer combination. Lookup-table construction runs in INT16 fixed point, while numerical restoration and cross-group accumulation run in HVX's QF32 floating-point format. For static attention, persistent K/V states use KV8, and layer metadata selects the state type required by each layer. Here, W4A16 denotes four-bit weights with FP16 activation interfaces, KV8 denotes persistent state precision, and intermediate precision follows the format used at each stage. The model-export pipeline and runtime preserve these tensor types and allocate the corresponding buffers.

Our FP8 Linear layers store E4M3 weight bytes with one scale per 128$\times$128 block and use FP16 inputs and outputs. Unlike GPTQ's integer codes, zero points, and contiguous 1D groups, E4M3 values and external block scales jointly define low-precision floating-point weights~\cite{fp8_formats}. eTorch-QNN keeps both weight formats as separate low-bit Linear paths rather than forcing them into one representation.

\subsection*{2.2 NPU Execution Units and Backend Boundaries}

Qualcomm Hexagon NPUs provide two complementary compute units: the HMX matrix extension for dense multiply--add operations on regular matrix tiles, and the HVX vector extension for unpacking, table lookup, integer accumulation, and local numerical conversion~\cite{tman}.

Our W4 LUT Linear targets single-request, single-token decoding. If weights are dequantized before HMX execution, a single input row underutilizes the matrix unit and cannot offset the conversion and data-movement overhead~\cite{tman}. Therefore, we map bit-serial lookup to HVX and index activation tables directly using bit patterns from compressed weights. HVX performs table construction, lookup, integer accumulation, and restoration without expanding the full weight matrix to floating point at runtime.

In contrast, FP8 Linear combines both units. HVX reorders activations and applies block scales, while HMX multiplies FP16 activations by FP8 weights and accumulates the results. The FP8 operator also uses direct memory access (DMA) to load weights into a tightly coupled memory (TCM) workspace. Across both deployments, standard operations outside custom Linear remain on native QNN. In our W4 lookup deployment, for example, prefill, the output head, and attention operations (QK, Softmax, and AV) run on native QNN. Selected decoding Linear projections instead run on LUT Linear through the same model-export and state interfaces.

At the toolchain level, ExecuTorch exports the PyTorch model and its static tensors into a computation graph. The Qualcomm backend then lowers supported operations into QNN subgraphs, where custom operator packages execute LUT Linear and FP8 Linear, while native QNN handles the remaining standard operators~\cite{executorch_qnn}. Within this architecture, kernel optimizations improve compressed-parameter access, scale restoration, and reduction order inside Linear layers. Graph optimizations reshape operator boundaries, tensor layouts, and data dependencies across projections and attention.

\subsection*{2.3 Bit-Serial Lookup and Sharing Scopes}

Decomposing each four-bit integer code into four bit planes gives $q_{n,k}=\sum_{b=0}^{3}2^b d_{n,k,b}$. Within each plane, bits from four adjacent input positions form a four-bit index $i_{n,u,b}=\sum_{j=0}^{3}2^j d_{n,4u+j,b}$, where $u$ indexes the four-input subgroup. Given the single-token input row $x\in\mathbb{R}^{1\times K}$, each subgroup defines a 16-entry signed lookup table listing all sign combinations of its four activations~\cite{tmac,tman}:
\[
L_u(i)=\sum_{j=0}^{3}\bigl(2\operatorname{bit}_j(i)-1\bigr)x_{4u+j}.
\]

Offline weight packing arranges integer codes into these four-bit indices so that the HVX VLUT16 instruction directly fetches activation partial sums at runtime, avoiding full FP16 weight reconstruction before multiplication. Because all four bit planes still require lookups, operator-level optimization focuses on reducing table construction before lookup and numerical restoration afterward.

Within an operator call, table construction depends only on activation combinations and not on the output-channel count. As a result, multiple output channels can share the same tables while reading their own weight indices. Wider projections let more channels share an input, although the backend may split them into multiple output tiles. Thus, projection fusion expands logical input sharing, while physical tiling and kernel buffers determine where tables are built and how far they are reused.

INT16 lookup-table entries are accumulated per bit plane in INT32, after which bit coefficients and quantization scales restore floating-point outputs. We use ``numerical restoration'' to denote integer-to-float conversion followed by applying the activation-table and weight-group scales. Along the input dimension, four adjacent activations form one lookup table, 128 weights form one quantization group, and 256 activations share one activation scale. Therefore, two adjacent weight groups share an activation scale while keeping separate weight scales. These sharing patterns directly guide our optimizations: shared inputs enable projection fusion, shared group scales enable integer bit-plane combination, and butterfly sign-combination with complementary symmetry reduces table-construction cost.

\subsection*{2.4 KV-Cache Compression and Static-Attention Costs}

Let $C$ denote the decoding graph's maximum static context capacity, and let Q, K, and V denote queries, keys, and values. Even when the valid history is shorter than $C$, static MatMul shapes do not shrink. Masking excludes invalid positions from the attention output, yet the QK and AV matrix multiplications still cover all $C$ positions for every query head. As the exported graph capacity grows, both computation and intermediate tensor sizes increase.

Let $N_\ell$ denote the number of layers, $H_q$ and $H_{kv}$ the query and KV head counts, $D$ the head dimension, and $b_{kv}$ the cache bit width. If we count only K/V elements (excluding metadata and temporary tensors) and include both QK and AV operations, static-cache storage in bytes and single-token attention multiply--accumulate (MAC) operations are
\[
\begin{aligned}
\mathcal S_{kv}&=2N_\ell H_{kv}CD\frac{b_{kv}}{8},\\
\mathcal A_{attn}&=2N_\ell H_qCD.
\end{aligned}
\]

Lowering $b_{kv}$ reduces cache memory without reducing the capacity term $C$ in attention arithmetic. Similarly, grouped-query attention (GQA) reduces the number of stored KV heads, yet every query head still computes its own attention output. Cache compression and query-head execution must therefore be optimized separately.

Graphs that execute query heads separately also introduce data-preparation overhead for historical and new K/V states. When AV uses a full concatenated V tensor, appending a single token still creates an intermediate tensor covering the entire static capacity. Moreover, query heads sharing a KV head repeat these small operations independently. To reduce this overhead, our graph rewrite lets AV use segmented V states directly, groups queries sharing a KV head into two-row matrix operations, and switches among graduated static attention capacities at runtime. This reduces intermediate-data preparation, small operator instances, and unnecessary full-capacity attention work while preserving full valid history and row-wise normalization.

\section*{3 eTorch-QNN: An Extendable Framework Based on ExecuTorch and QNN}

Figure 1 shows the end-to-end deployment flow of eTorch-QNN and where each optimization is applied. During offline model conversion and compilation, eTorch-QNN imports GPTQ W4 and GGUF FP8 weights, maps quantized parameters to custom Linear operators, and applies graph optimizations based on model structure and context configuration. ExecuTorch then exports the modified model as a static computation graph, and its Qualcomm backend lowers supported operations into QNN subgraphs that QNN compiles for the Qualcomm NPU. At runtime, ExecuTorch manages prefill, decoding, and input--state exchange while the compiled QNN graph runs device computation. Visual-prefix and layer-specific state interfaces support both text and image--text models, and the low-bit Linear path is selected according to weight representation.

\begin{figure*}[!t]
\centering
\includegraphics[width=\textwidth]{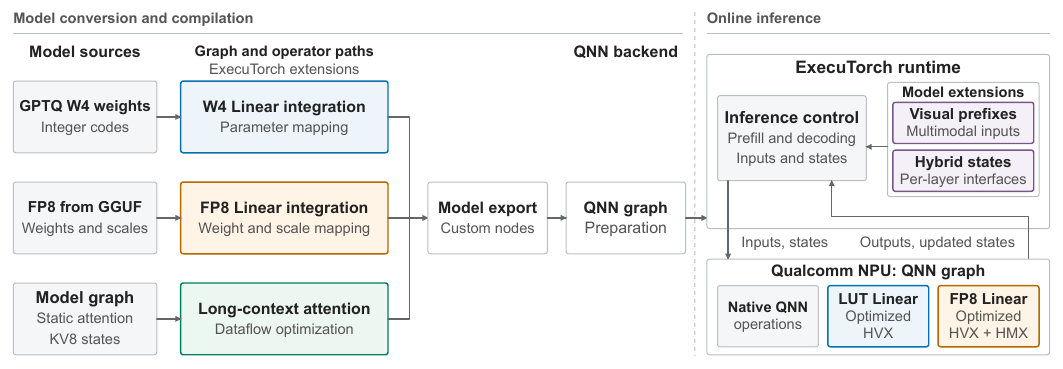}
\caption{Overall eTorch-QNN deployment framework. Offline, the framework imports quantized weights, rewrites the model graph, and compiles supported subgraphs with QNN. At runtime, ExecuTorch passes inputs and layer states to the compiled QNN graph and receives outputs and updated states. Custom Linear is selected by weight representation and configuration, KV8 denotes persistent K/V state precision, and visual-prefix and hybrid-state interfaces are selected by input task and model structure. Colored boxes identify our extensions and optimizations; gray and white boxes denote model sources and shared components.}
\label{fig:1}
\end{figure*}

\subsection*{3.1 W4 Weight Integration}

To support four-bit weight quantization (W4), eTorch-QNN imports external GPTQ checkpoints and aligns their quantization semantics with the device storage layout. External model files provide integer weights, group scales, zero points, and input-group mappings, which the frontend retains in the exported computation graph~\cite{gptq,executorch_qnn}. During offline packing, the backend assumes contiguous 128-weight groups and reorders integer codes to match the kernel's access order; at runtime, QNN schedules the operators while lookup kernels read compressed weights directly.

During import, quantization parameters are bound to each projection. A reference implementation dequantizes weights using the group mappings to compute reference outputs; shape inference returns only output dimensions, allowing the exported model to retain the custom operator. At compile time, the QNN operator conversion module unpacks zero points, checks quantization metadata, and generates static device parameters. For GPTQ v1 checkpoints, zero-point unpacking adds 1 to each unpacked value; for v2 checkpoints, it uses the unpacked value directly. Under symmetric W4 quantization, both formats decode to a zero point of $z=8$.

Although the frontend keeps the group-mapping field \texttt{g\_\allowbreak{}idx}, device weight packing uses contiguous groups along the input dimension. Imported model files must therefore be organized into contiguous groups of 128 weights along the input dimension, so that parameter interpretation and layout conversion use consistent zero points and group boundaries.

The offline layout uses a four-input lookup pattern as its basic unit. Packing first extracts four bit planes and combines bits from four adjacent input positions into a four-bit index in each plane. It then reorders these indices in blocks of 128 output channels and tiles of 256 input positions (default), storing two four-bit indices per byte. Group scales are stored in FP16 in the same output-block and input-tile order so that weight indices, LUT subgroups, and scales follow a matching access order. As a result, runtime execution can issue VLUT16 lookups directly and convert and scale integer results at each weight-group boundary.

In the Qwen3-1.7B deployment, GPTQ parameters are bound to decoding projections while prefill, the output head, and attention remain on native QNN. Shared inputs across QKV and Gate/Up projections further enable graph-level projection fusion, as detailed in Section 6.1.

\subsection*{3.2 FP8 Weight Integration}

For higher-precision low-bit deployment, eTorch-QNN imports GGUF FP8 models by passing raw E4M3 weight bytes and their block scales directly to a custom Linear operator~\cite{fp8_formats}. Integration scope is defined by weight representation and matrix-shape alignment, while QNN graph preparation generates the HMX device layout offline.

Let activations be $A\in\mathbb{R}^{M\times K}$ and let the weight-code matrix $E\in\{0,\ldots,255\}^{N\times K}$ store raw E4M3 bytes, with block-scale matrix $S$ covering $N/128$ output blocks and $K/128$ input blocks. Let $f(e)$ denote the model-defined E4M3 value and $s$ the imported scales converted to FP16. The approximate weights and Linear output are
\[
\widehat W_{n,k}=s_{\lfloor n/128\rfloor,\lfloor k/128\rfloor}f(E_{n,k}),
\qquad Y=A\widehat W^\top.
\]

Each scale covers 128 output channels and 128 input positions. Because scales can differ across output blocks and adjacent $K$ blocks, each scale must be applied to its corresponding input-block contribution before that contribution enters the output sum. The operator preserves the model's FP8 values and block partitioning, while graph preparation reorders bytes for HMX and normalizes negative zero to zero.

In the exported computation graph, the custom FP8 Linear operator takes FP16 activations, raw E4M3 weight bytes stored in a one-byte integer tensor, and FP16 block scales. During execution, the device kernel interprets these integer bit patterns as FP8 values. Values in \texttt{weight\_\allowbreak{}scale\_\allowbreak{}inv} are used directly as multiplicative block scales rather than inverted. During import, the framework converts scale precision and attaches four-dimensional shape metadata while keeping weights and scales in row-major order. Contiguous $K$ positions in weights and contiguous input blocks in scales therefore align by input-block coordinate.

At the device boundary, the first three activation dimensions are flattened into $M$ rows and mapped to $M\times N$ outputs. This HMX path requires $K$ and $N$ to be multiples of 128, constant weights and scales, and a bias-free Linear transform. Single-token decoding uses $M=1$. Activation tiles with fewer than 32 rows are zero-padded, and only valid output rows are written back. Using FP16 inputs and outputs lets the custom operator work directly with surrounding text-backbone operations while keeping the FP8 weight layout internal.

\subsection*{3.3 Model Export and QNN Execution Interfaces}

ExecuTorch exports the PyTorch model, including both custom Linear layers and standard operations, into a static computation graph. Its Qualcomm backend then lowers supported operations into QNN subgraphs, which QNN compiles for the NPU~\cite{executorch_qnn}. Dedicated custom operator packages execute lookup and FP8 Linear, while native QNN handles QK, Softmax, AV, and other standard operations. For FP8, QNN Hexagon Tensor Processor (HTP) graph-preparation rewrites prepare constant weights and the TCM workspace before running the HMX kernel. Both weight formats therefore share the same model-export and device execution pipeline.

On the host, the runtime manages model calls and input--state exchange, while the QNN backend triggers device execution via RPC and manages input, output, and state buffers through shared-memory interfaces. Guided by model metadata, the runner selects each layer's cache type, reads states from the previous step, and stores updated states. Parameter and state extensions are built on top of open model-export and runtime interfaces, while standard operators continue to run through QNN graph execution. As a result, new models can adopt eTorch-QNN's low-bit kernels through parameter mapping, input organization, and state binding.

Figure 2 details these model-specific extensions and QNN execution interfaces. Text embeddings and an optional visual prefix form the prefill input, after which the runtime runs the backbone graph and passes states to continued decoding via layer-specific state interfaces. Because input and state handling is independent of Linear weight representation, the W4 and FP8 paths share the same input and state interfaces.

\begin{figure}[!htbp]
\centering
\includegraphics[width=\columnwidth]{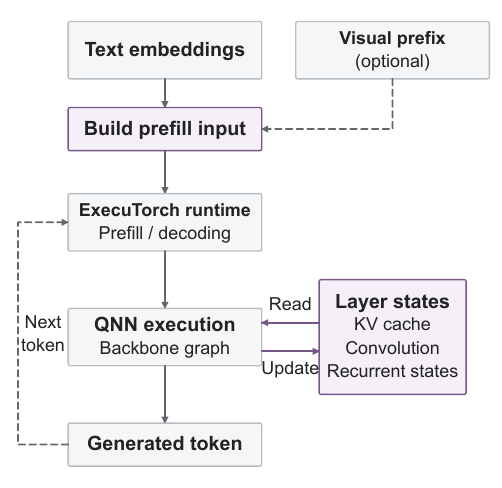}
\caption{Model extensions and QNN execution. Text embeddings and an optional visual prefix form the prefill input, and the runtime executes the backbone graph through QNN interfaces. Each generated token becomes the input to the next decoding step, during which layer-specific state management reads previous states and stores updates. Purple modules correspond to the input and state extensions in Figure 1.}
\label{fig:2}
\end{figure}

\subsection*{3.4 Model Inputs and Visual Prefixes}

Text prefill takes prompt embeddings directly, while image--text prefill combines visual-encoder outputs with text embeddings. In Qwen3.5-0.8B, visual tokens and text embeddings enter the hybrid backbone together with positional information provided by three-axis multimodal rotary position embedding (mRoPE). Because visual-prefix assembly is configured independently of text-weight quantization, multimodal inputs feed into the FP8 text backbone without changing the surrounding prefill or decoding flow.

\subsection*{3.5 Layer-Specific States and Concurrent Execution}

To support hybrid model architectures, the backend binds each layer's state buffer according to layer type and metadata instead of assuming a uniform K/V cache. For example, Qwen3.5-0.8B~\cite{qwen35} has 24 layers: 18 Gated DeltaNet~\cite{gateddelta} layers maintain convolution and recurrent states, while six full-attention layers maintain KV caches. Prefill initializes these layer-specific states, and each decoding step reads and updates the corresponding buffers.

FP16 deployment of MiniCPM-V 4.6~\cite{minicpmv46} likewise reuses these visual-prefix and layer-specific state interfaces to feed visual inputs into text decoding. This example illustrates interface reuse across multimodal models and weight precisions.

For multi-task workloads, each process runs an independent model replica bound to a dedicated NPU core. Every process maintains its own inputs and layer states while reusing the same model-export, operator-integration, and execution pipeline. Section 7.2 and Section 7.4 evaluate concurrency with same-model and mixed-model replicas across cores, respectively.

\section*{4 Proposed Optimized Four-Bit Lookup-Based Linear Computation}

LUT Linear targets single-request, single-token decoding. It uses bit patterns in compressed weights to index activation lookup tables, while HVX executes table construction, lookup, integer accumulation, and numerical restoration. Building on the offline-packed W4 (group size 128) layout from Section 3.1, Figure 3 outlines our optimized HVX operator. While preserving full compatibility with the existing weight layout and graph interface, we introduce four optimizations over original T-MAN~\cite{tman}: (1) 64-wide INT16 butterfly table construction with separated center extraction, (2) zero-spill interleaved lookup with groupwise integer combination and fused power-of-2 scaling, (3) branch-free $\epsilon$-compensated QF32 accumulation, and (4) scheduler-aligned operator registration.

\begin{figure}[!htbp]
\centering
\includegraphics[width=\columnwidth]{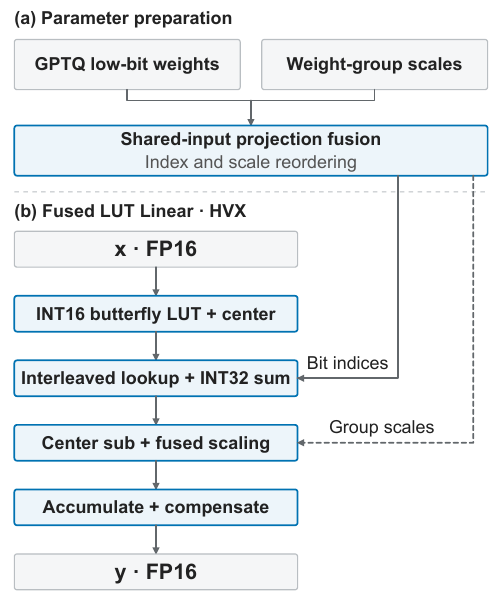}
\caption{LUT Linear parameter preparation and HVX execution. Parameter preparation packs compatible projections and reorders weight indices and group scales. At runtime, a 64-wide INT16 butterfly builds the lookup table and group center sums, followed by zero-spill interleaved lookup, groupwise integer combination, post-reduction center subtraction, and fused power-of-2 scaling. The nonzero initialization vector is subtracted after all groups, and the output is converted to FP16.}
\label{fig:3}
\end{figure}

\subsection*{4.1 64-Wide INT16 Butterfly LUT Construction and Center Extraction}

Within a single call to LUT Linear, the kernel builds INT16 lookup tables and per-phase metadata across the input dimension $K$ (a multiple of 256) in a compact, 128-byte-aligned thread-local workspace, and then loops over 128-channel output blocks ($N$ a multiple of 128). Reusing this per-thread workspace avoids graph-level scratch tensors and per-call heap allocation. It stores the $8\times K$-byte INT16 lookup table (16 entries per four-activation subgroup), per-phase power-of-2 scales ($K/256$ elements), and per-group INT32 center sums ($K/128$ elements).

Original T-MAN~\cite{tman} constructs sign combinations in 32-wide QF32 floating point and scales and quantizes all 16 table entries per subgroup. We instead move table construction entirely into 64-wide INT16 fixed point and separate center correction from the lookup table. For each 256-activation phase (64 four-input subgroups spanning two 128-weight groups), the kernel de-interleaves the four positions of every subgroup into four 64-lane FP16 vectors and finds the phase maximum magnitude with a single vector reduction. Using integer bit operations on the FP16 exponent (with zero floating-point divisions), it selects a power-of-2 quantization exponent $e_p$ such that every quantized input $a_k = \operatorname{round}(x_k \cdot 2^{-e_p})$ obeys $|a_k| \le 7676$.

Instead of quantizing 16 table entries after summation, the kernel scales and saturates only the four input vectors into 64-lane INT16 vectors $q_0, q_1, q_2, q_3$ before table combination. A two-stage dependency-free butterfly network then computes all eight odd-indexed signed combinations in parallel, followed by eight exact INT16 negations for the even complements:
\[
\begin{alignedat}{2}
p_{01},m_{01} &= q_0 \pm q_1, &\, p_{23},m_{23} &= q_2 \pm q_3, \\
L(15),L(3) &= p_{01} \pm p_{23}, &\, L(13),L(1) &= m_{01} \pm p_{23}, \\
L(7),L(11) &= p_{01} \pm m_{23}, &\, L(5),L(9) &= m_{01} \pm m_{23}, \\
L(2m) &= -L(15 - 2m), &\, m &\in \{0,\ldots,7\}.
\end{alignedat}
\]

Each entry matches the standard binary-indexed signed table $L_u(i) = \sum_{j=0}^{3}(2\operatorname{bit}_j(i)-1)a_{4u+j}$, keeping offline weight packing unchanged. Because $|a_k| \le 7676$, every entry satisfies $|L_u(i)| \le 4 \times 7676 = 30{,}704 < 32{,}767$, so neither the butterfly additions nor exact negation can overflow INT16 or reach $-32{,}768$. Building all 16 entries across a 256-activation phase requires only 20 parallel 64-wide INT16 vector additions and subtractions, eliminating all QF32 sign-combination arithmetic.

Because center offsets are kept out of the lookup table, $L_u(15) = a_{4u} + a_{4u+1} + a_{4u+2} + a_{4u+3}$ directly provides each subgroup's quantized activation sum. Immediately after the butterfly stage, the kernel reduces $L_u(15)$ over each half of the phase to obtain the two 128-weight group center sums $C_{2p}$ and $C_{2p+1}$, overlapping the vector-to-scalar readback with the subsequent table transpose.

\subsection*{4.2 Groupwise Integer Combination, Interleaved Lookup, and Fused Scaling}

Original T-MAN restores each of the four bit planes separately to floating point before combining them across planes. For symmetric four-bit GPTQ weights with zero point $z=8$ and bit planes $q_{n,k} = \sum_{b=0}^{3} 2^b d_{n,k,b}$, the signed bits satisfy $\sum_{b=0}^{3} 2^b(2d_{n,k,b}-1) = 2q_{n,k} - 15$. Within a 128-weight group, all four bit planes share the same phase scale $2^{e_p}$ and weight scale $s_{n,g}$. We therefore reorder the inner loop to traverse all four planes consecutively inside each group, combine their INT32 sums via nested shifts and additions, and subtract the group center sum $C_g = \sum_{k:g(k)=g} a_k$ before floating-point restoration:
\[
\begin{aligned}
A_{n,g,b} &= \sum_{u \in \mathcal{U}_g} L_u(i_{n,u,b}), \\
I_{n,g} &= \bigl((2A_{n,g,3} + A_{n,g,2})\cdot 2 + A_{n,g,1}\bigr)\cdot 2 + A_{n,g,0}, \\
y_{n,g} &\approx s_{n,g} \cdot 2^{e_p - 1} \bigl(I_{n,g} - C_g\bigr).
\end{aligned}
\]

Because $\frac{1}{2}(2q_{n,k} - 15 - 1) = q_{n,k} - 8$, scaling $I_{n,g} - C_g$ by $2^{e_p - 1} s_{n,g}$ recovers the exact group inner product without adding a second quantization step inside the lookup table. Across 32 subgroups per 128-weight group, $|I_{n,g}| \le 15 \times 32 \times 30{,}704 = 14{,}737{,}920$ and $|C_g| \le 32 \times 30{,}704 = 982{,}528$, keeping $I_{n,g} - C_g$ well within INT32 range. Reordering the loop also keeps output-block accumulation in registers across input phases and removes the separate floating-point bit-plane combination stage.

We further optimize the groupwise lookup and restoration loop in three ways:

\textbf{Mask-free index extraction.} Hexagon's 16-entry vector lookup instruction inspects only the low four bits of each byte and ignores the high four bits. Low nibbles enter lookup directly, while high nibbles require only a 4-bit right shift. This eliminates 64 redundant bitwise-AND mask instructions per 128-weight group.

\textbf{Zero-spill interleaved lookup.} Hexagon HVX provides 32 vector registers alongside parallel lookup, load, and ALU slots per VLIW packet. Aggressive unrolling across bit planes and table vectors exceeds the register file and causes heavy stack spilling. Instead, we avoid over-unrolling and manually interleave two adjacent lookup-and-weight streams per inner iteration, hiding multi-cycle lookup latency in wide INT32 accumulators while keeping zero vector spills on the hot path.

\textbf{Fused power-of-2 phase scaling.} After INT32-to-float conversion, multiplying by the activation phase factor $2^{e_p - 1}$ and the FP16 weight scale $s_{n,g}$ separately requires repeated vector multiplications. During table construction, we instead split the total exponent $E_p = e_p - 1$ into
\[
e_{\mathrm{hf}} = \operatorname{clamp}(E_p, -14, 15), \qquad e_{\mathrm{rem}} = E_p - e_{\mathrm{hf}},
\]
and store the exact FP16 power of two $2^{e_{\mathrm{hf}}}$. In the main loop, widening FP16 weight scales into QF32 simultaneously multiplies them by $2^{e_{\mathrm{hf}}}$ at zero extra cost. Because QF32 has an 8-bit exponent (range $[-126, 127]$), the fused product stays strictly normal across the full FP16 scale range without overflow or extra rounding. Whenever every phase satisfies $e_{\mathrm{rem}} = 0$ (covering $\max |x| \in [15/32, 65{,}504]$), a branch-free fast path reduces scaling multiplications per 128-weight group from 32 in original T-MAN to 6 ($-$81.3\%). Only very small or subnormal activations apply the residual factor $2^{e_{\mathrm{rem}}}$, preserving full FP16 dynamic range.

\subsection*{4.3 Branch-Free QF32 Accumulator Initialization}

After fused scaling, each 128-weight group produces four QF32 vectors that accumulate across all $G = K/128$ groups in each 128-channel output block. Initializing accumulators with a first-group branch inside the loop disrupts vector scheduling and inserts extra format conversions per group. Conversely, on tested Hexagon hardware, initializing QF32 accumulators to unnormalized all-zero vectors causes FP16 conversion to produce \texttt{Inf} in half of the output channels when activations are identically zero.

To keep the loop branch-free and numerically safe, we initialize the four QF32 accumulators at block entry with a uniform nonzero seed $\epsilon = 2^{-16}$. Every group then executes the same QF32 vector-addition instruction, enabling dual-issue of scaling and accumulation. After the $K$ loop completes, the kernel reconstructs $\epsilon$ at the tail (avoiding extra live registers inside the loop) and subtracts it before FP16 conversion:
\[
y = \operatorname{FP16}\bigl(((\epsilon \oplus y_0) \oplus \cdots \oplus y_{G-1}) \ominus \epsilon\bigr),
\]
where $\oplus$ and $\ominus$ denote device QF32 addition and subtraction. Under all-zero activations, $\epsilon \ominus \epsilon$ produces a normalized zero that converts cleanly to \texttt{+0.0}.

\subsection*{4.4 Scheduler-Aligned Memory and Cost Registration}

Achieving high throughput on a multi-threaded NPU requires aligning custom HVX operators with QNN HTP's global DMA engine and parallel scheduler. Declaring compressed weights, group scales, and activations as TCM-managed tensors lets HTP prefetch weights into TCM across all 8 HVX threads while preceding operators execute, whereas keeping temporary lookup tables in compact per-thread memory avoids graph-level scratch nodes and preserves TCM capacity for KV caches.

In addition, custom operator cost registration directly governs multi-thread dispatch. Keeping QNN's default high-cost registration with HVX resource flags guides HTP's graph scheduler to parallelize output slices across all 8 HVX threads with cross-layer prefetching. In contrast, declaring a lightweight cost for a weight-heavy TCM operator leads the scheduler to serialize slices onto few TCM slots, severely degrading multi-thread utilization and end-to-end decoding latency. Keeping standard registration also preserves full interface compatibility with compiled ExecuTorch graphs.

\subsection*{4.5 Theoretical Operation Comparison}

Table 1 compares the theoretical operation and scale-load counts of our optimized W4 LUT Linear operator against the public T-MAN reference implementation~\cite{tman}. The upper group covers groupwise lookup and numerical restoration in the main loop (counted per 128-channel output block and 128-weight group, with scaling multiplications reported for the $e_{\mathrm{rem}} = 0$ fast path), and the lower group covers lookup-table construction across a 256-activation phase (64 four-input subgroups).

\begin{table}[!tbp]
\centering
\caption{Theoretical operation comparison between original T-MAN and our optimized W4 LUT Linear operator.}
\label{tab:1}
\small
\setlength{\tabcolsep}{2.5pt}
\renewcommand{\arraystretch}{1.10}
\begin{tabularx}{\linewidth}{>{\raggedright\arraybackslash}X c c r}
\toprule
Operation & \multicolumn{1}{c}{T-MAN~\cite{tman}} & \multicolumn{1}{c}{eTorch-QNN} & \multicolumn{1}{r}{Change} \\
\midrule
INT32-to-float conv. & 16 & 4 & $-$75.0\% \\
Group-output accum. & 16 & 4 & $-$75.0\% \\
Scaling multiplications & 32 & 6 & $-$81.3\% \\
Weight-scale loads & 8 & 2 & $-$75.0\% \\
Redundant mask ops & 64 & 0 & Eliminated \\
FP bit-plane combine & Required & None & Eliminated \\
\addlinespace[3pt]
Sign-comb. table ops & 64 (QF32) & 20 (INT16) & $-$68.8\% \\
Quantized items & 16 & 4 & $-$75.0\% \\
\bottomrule
\end{tabularx}
\end{table}

For a Linear layer of shape $(M, N, K)$ with 128-channel output blocks and 128-weight groups, groupwise integer combination cuts INT32-to-float conversions, group-output accumulations, and weight-scale loads by 75.0\% and removes the separate floating-point bit-plane combination stage. Fused power-of-2 phase scaling further cuts fast-path scaling multiplications per group from 32 to 6 ($-$81.3\%), and mask-free index extraction eliminates all 64 redundant mask operations per group. During table construction, 64-wide INT16 butterfly arithmetic cuts sign-combination vector operations from 64 QF32 operations to 20 INT16 operations ($-$68.8\%) and reduces quantized items per subgroup from 16 table entries to 4 input activations ($-$75.0\%).

By cutting both table-construction and numerical-restoration overhead while maintaining full 8-thread HVX utilization, these kernel optimizations push single-token W4A16 lookup execution toward the single-core memory-bandwidth ceiling. Section 6 and Section 7 show how combining this kernel with static computation-graph optimizations and cross-core concurrency translates into end-to-end decoding throughput gains on SA8797.

\section*{5 Proposed Linear Computation Design for FP8 Weights}

The FP8 path runs low-precision floating-point matrix multiplication directly on HMX and uses HVX for activation layout and block-scale handling. As shown in Figure 4, it preserves E4M3 values and block-scaling semantics while organizing offline weight packing, activation-side scaling, and continuous matrix accumulation into one execution pipeline. Building on the weight format and operator interface in Section 3.2, this section describes the constant-weight layout, activation-side block scaling, and double-buffered accumulation.

\begin{figure}[!htbp]
\centering
\includegraphics[width=\columnwidth]{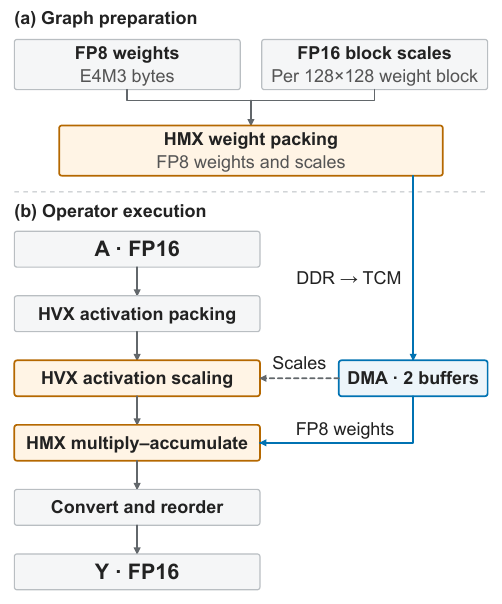}
\caption{FP8 Linear weight preparation and execution. Graph preparation packs FP8 weights and block scales for HMX. At runtime, double-buffered DMA transfers packed records to TCM, HVX applies block scales to activations, and HMX accumulates across the full input dimension. After HMX accumulates contributions from all input blocks, the kernel converts the result to FP16 and writes it back in row-major order.}
\label{fig:4}
\end{figure}

\subsection*{5.1 Constant-Weight Layout for HMX}

During compilation, QNN HTP graph preparation reorders constant row-major weights once into HMX 32$\times$32 tiles and normalizes E4M3 negative zero, so online decoding reads the packed records directly. Each packed record covers 32 output channels and 128 input positions, combining four FP8 tiles with a 256-byte FP16 scale region for 4352 bytes in total. The four packed records belonging to the same 128$\times$128 model scale block each carry a copy of that block scale, giving a total packed weight size of
\[
\mathcal B_{\mathrm{FP8}}=4352\frac{N}{32}\frac{K}{128}
=\frac{17}{16}NK\ \text{bytes}.
\]

Even with repeated scales and alignment padding, this packed size remains smaller than uncompressed FP16 weights ($2NK$ bytes). Moreover, each record brings both weight tiles and their block scales into TCM together for HMX multiplication and HVX activation scaling.

\subsection*{5.2 Applying Shared Block Scales to Activations}

For an output block $b$ of 128 channels, let $A_h$ denote the 128-position activation blocks along $K$ and $F_{b,h}$ denote the corresponding unscaled E4M3 weight block. The shared scalar block scale $s_{b,h}$ can then be moved from weights to activations:
\[
Y_b=\sum_h A_h(s_{b,h}F_{b,h})^\top
=\sum_h(s_{b,h}A_h)F_{b,h}^\top.
\]

Because $s_{b,h}$ generally differs across input blocks $h$, each scale must be applied before its partial product is added to the output sum. Moving $s_{b,h}$ onto activations allows consecutive input-block products to accumulate directly inside the same HMX accumulator. This avoids writing partial outputs back after every block for HVX scaling and summation.

In this HMX instruction path, the hardware column scale/bias table is fixed at FP16 $-$1.0, and HVX multiplies each model block scale by 256 before applying it to the activations. Together, these two factors apply the numerical correction required by the instruction path without modifying the stored model scales.

At runtime, the kernel first caches reordered, unscaled activations and then creates a scaled copy for the current 128-channel output scale block. Within one DMA transfer chunk, up to four adjacent 32-channel output tiles reuse this scaled activation copy, and the cache is refreshed when crossing DMA chunk boundaries. Therefore, the 128$\times$128 model scale block and the DMA chunk size jointly determine the activation reuse range.

\subsection*{5.3 Data Transfers and Continuous Matrix Accumulation}

Two 256 KiB weight buffers in TCM alternate between DMA transfers and HMX computation: the first DMA transfer overlaps activation preparation, and later transfers overlap computation on the current chunk. Because all $K$-dimension records for one output tile must fit inside a single 256 KiB buffer, this configuration supports $K$ up to 7680 in multiples of 128.

HMX clears its accumulator once for each activation-row and output-tile pair, and then accumulates continuously across the full $K$ dimension without intermediate partial-sum write-backs. Once the full $K$ reduction completes, the accumulator is converted to FP16, and HVX restores row-major order while writing back only valid rows.

\section*{6 Computation-Graph Optimization for Various Context Lengths}

Alongside kernel-level optimizations, eTorch-QNN reorganizes computation graphs and data dependencies for different static context capacities (CL). Valid graph transformations depend on weight format, model structure, and tensor shapes. A larger static context capacity increases the dimensions of attention matrix multiplications and intermediate tensors, shifting the main decoding bottleneck from Linear layers toward static attention.

Projection fusion exploits shared inputs and compatible quantization parameters, while lookup-stage fusion collapses internal Linear stages into one graph node; both apply across all static context capacities. At shorter static contexts, Linear scheduling and intermediate-buffer traffic dominate decoding, so Linear fusion suffices on top of the original attention graph. At longer contexts such as CL4096 (evaluated in Sections 7.2 and 7.4), fixed-capacity KV8 attention becomes a primary bottleneck. We therefore add aligned AV partitioning, two-query grouping, and multi-capacity candidate switching while preserving full Softmax, persistent state updates, and the original query-head order.

\subsection*{6.1 Linear Operator Fusion}

Linear operator fusion merges compatible shared-input projections and encapsulates lookup stages into one graph node, reducing both graph-node count and intermediate-buffer reads and writes during decoding.

Projections that share the same input are concatenated along their output dimension. For bias-free projections with GPTQ approximate weights $\widehat W_a$ and $\widehat W_b$, concatenation satisfies
\[
[Y_a,Y_b]=x[\widehat W_a^\top,\widehat W_b^\top].
\]

This fusion requires the same activation tensor, matching input dimensions, weight precision, group size, symmetry, zero-point definition, and input grouping, as well as device-aligned output widths. Integer weights, group scales, and zero points are concatenated along the output dimension. Each output channel keeps its own quantization parameters (so scale values do not need to match across projections), and the combined output is split back at the original projection boundaries.

Within each decoding layer of Qwen3-1.7B~\cite{qwen3}, the Q, K, and V projections use the same input activations, and the Gate and Up projections share another. Fusing them produces QKV and Gate/Up projections of output widths 4096 and 12288, respectively. Because the attention-output and Down projections take different inputs, they run separately, reducing seven projections per layer to four logical LUT Linear nodes.

Lookup-stage fusion further encapsulates table construction, lookup, and bit-plane combination into a single LUT Linear graph node, eliminating separate output-combination nodes and their intermediate floating-point buffers (Section 4).

\subsection*{6.2 Attention-Graph Optimization for Long Contexts}

At larger static context capacities such as CL4096, fixed-dimension KV8 attention introduces substantial overhead from V preparation and per-head scheduling, even when the valid history is short. Figure 5 shows our long-context attention rewrite (corresponding to the attention-dataflow optimization in Figure 1). Two query heads sharing a KV head stay grouped across QK, row-wise Softmax, and AV. After full-sequence normalization, attention probabilities and V states are split at the same aligned boundary. Each probability segment is multiplied by its matching V segment, and the resulting partial outputs are summed before being restored to the original query-head order.

\begin{figure}[!htbp]
\centering
\includegraphics[width=\columnwidth]{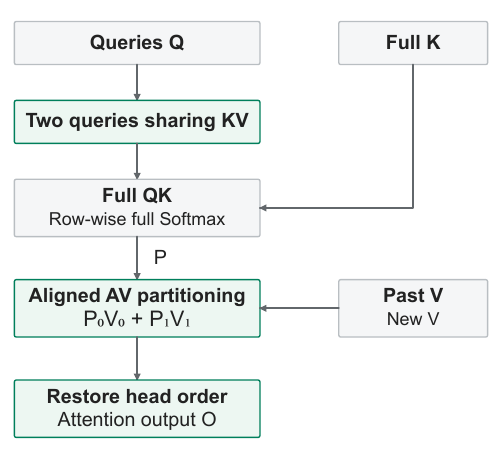}
\caption{Long-context KV8 attention-graph optimization. Two query heads sharing a KV head form a two-row group for full QK and row-wise full-sequence Softmax. After Softmax, the graph splits the probability matrix P and value tensor V at the same aligned boundary, sums the two AV products, and restores the original query-head order. The historical V prefix is used directly, and only the short V tail requires concatenation; the same rewritten dataflow is applied across the static candidate graphs in Section 6.2.3. Green modules correspond to the attention-dataflow optimization in Figure 1.}
\label{fig:5}
\end{figure}

\subsubsection*{6.2.1 Aligned AV Partitioning after Full Softmax}

Splitting AV after full-sequence Softmax avoids constructing a full concatenated V intermediate tensor. For each query head, attention probabilities and output over the full capacity $C$ are
\[
P=\operatorname{softmax}(QK^\top/\sqrt D+B),\qquad O=PV.
\]

In this configuration, the head dimension is $D=128$, and $B$ masks invalid positions. Because attention scores for cached positions and the new position must share the same Softmax denominator, we keep the full K concatenation, QK multiplication, and full-sequence Softmax intact. In contrast, V participates only in the linear weighted sum after Softmax, so its historical and new segments can be multiplied separately and then added.

In the original static QNN graph, AV consumes a single full-capacity value tensor formed by concatenating the cached slots $V_{\mathrm{past}}$ with the new value $V_{\mathrm{new}}$. Instead, splitting the full-sequence Softmax output $P$ at matching sequence positions gives
\[
O=P_{\mathrm{past}}V_{\mathrm{past}}+
P_{\mathrm{new}}V_{\mathrm{new}}.
\]

Each probability segment multiplies its matching V segment, and the two partial outputs are added to recover the attention output. Because the split happens after full-sequence normalization, both segments share the same Softmax denominator over all valid positions; normalizing them separately would change their probability weights and alter the attention result. This rewrite removes the full-capacity V intermediate prepared for AV while keeping persistent KV cache storage and updates unchanged. In addition, placing V slicing and concatenation right after Softmax (immediately before AV) shortens the lifetime of intermediate tensors.

However, splitting directly at the boundary between historical tokens and the single new token produces matrix shapes that tile poorly on hardware. For a single-token update at $C=4096$, direct splitting gives reduction lengths of 4095 and 1. The V tail has only one row and the historical segment is unaligned, limiting tiling efficiency in native QNN MatMul. To avoid unaligned shapes, we move the split boundary to a multiple of 128, $C_0=128\lfloor(C-1)/128\rfloor$. The historical prefix of length $C_0$ directly forms $V_0$, the remaining history and new token are concatenated into a short tail $V_1$, and $P$ is split at the same index:
\[
O=P_0V_0+P_1V_1.
\]

At $C=4096$, the two segments have lengths 3968 and 128, so the tail concatenates only 127 historical V positions and one new position. Keeping total MACs unchanged, this rewrite aligns both reduction dimensions to 128 (avoiding the unaligned 4095/1 split) while cutting V concatenation from 4096 positions down to 128, balancing MatMul tiling efficiency against intermediate data preparation.

For quantization consistency, the prefix reuses the quantization parameters of the cached values. The short tail retains the original concatenation and any required requantization nodes before AV, ensuring that each segment enters MatMul in its expected format. This aligned path applies to single-token decoding graphs that have both a historical prefix and a historical tail.

\subsubsection*{6.2.2 Two-Query Grouping throughout Attention Computation}

Two-query grouping uses 2:1 GQA sharing to pack the two query heads associated with each KV head into two matrix rows, halving the number of single-row attention branches. In Qwen3-1.7B, for example, 16 query heads share 8 KV heads~\cite{qwen3,gqa}. Under per-head execution, two separate single-row branches read the same K/V tensors twice.

Packing each shared-KV query pair into two rows replaces two $[1,1,1,128]$ inputs with one $[1,1,2,128]$ input. Multiplying by the shared $[1,1,128,C]$ key tensor produces a $[1,1,2,C]$ QK score matrix, where rows correspond to the two query heads and columns correspond to capacity $C$. The attention mask applies row-wise over the same valid positions, Softmax normalizes each row independently along $C$, and each AV segment outputs $[1,1,2,128]$.

This two-row layout preserves full query-head independence: the two rows share K/V inputs, yet each row keeps its own query vector, attention scores, and Softmax denominator. On Qwen3-1.7B, compared with a per-head graph using two AV segments, per-layer operator counts drop from 16 to 8 for QK and Softmax, from 32 to 16 for AV, and from 16 to 8 for Add. Total MACs remain unchanged, while halving the attention branches reduces the number of operators in the exported graph and gives each MatMul a wider row dimension.

To avoid extra splits and concatenations around attention, we extend two-query grouping from per-head Q preprocessing all the way to attention output restoration. Grouping only right before QK would still leave per-head operations upstream and extra splits and concatenations downstream. Therefore, per-head normalization (Norm) and rotary position embedding (RoPE) run on shape $[1,2,1,128]$. Keeping an explicit head dimension of size 2 ensures that Norm computes statistics independently over each head's 128 features, rather than flattening both heads into 256 features and changing Norm statistics. A simple reshape to $[1,1,2,128]$ then maps the two heads onto MatMul rows without concatenating single-head outputs before QK.

Some quantization configurations also apply an optional per-head Hadamard rotation (R3) shared by Q and K using a normalized 128-dimensional Hadamard matrix. When shared R3 is enabled, one two-row MatMul rotates both grouped queries together. This cuts per-layer Q-side R3 operators from 16 single-row instances to 8 two-row instances while keeping each head's 128-feature space intact. The rewrite also preserves the requantization nodes from Q to R3 and from R3 to QK so numerical conversions happen at the original operator boundaries.

After summing the two AV segments, the eight two-row group outputs are concatenated once along the query-row dimension in group order and reshaped directly to hidden size 2048 for the output projection. Both the row order inside each group and the order across groups match the original 16-head layout, avoiding a split into 16 single heads before concatenation. Together, full-sequence Softmax, independent per-head transforms, preserved quantization boundaries, and consistent head ordering maintain the same attention function in exact arithmetic. In quantized execution, however, splitting AV changes the order of intermediate operations and may affect rounding.

\begin{table*}[!t]
\centering
\caption{Qwen3-1.7B decoding throughput at CL4096 on SA8797 across five output lengths (single-process / four-process aggregate, tokens/s). AR (P/D) denotes prefill/decode invocation widths. Genie1 runs w/ native KV (AR128/AR32); Genie2 runs w/o native KV (AR256/AR1, KV8); eTorch-QNN runs w/o native KV and w/ four-candidate switching (AR256/AR1, KV8). Best throughput per column is in bold.}
\label{tab:2}
\footnotesize
\setlength{\tabcolsep}{3.5pt}
\renewcommand{\arraystretch}{1.10}
\begin{tabularx}{\linewidth}{>{\raggedright\arraybackslash}X c c c c c c c c}
\toprule
Framework & AR (P/D) & Native KV & 4-Cand. & \multicolumn{5}{c}{Generated tokens (1-proc / 4-proc, tokens/s)} \\
\cmidrule(lr){5-9}
 & & & & 128 & 256 & 512 & 1024 & 2048 \\
\midrule
Genie1 (w/ native KV) & 128/32 & $\checkmark$ & $\times$ & 51.32 / 161.56 & 51.10 / 161.27 & 50.47 / 162.06 & 49.04 / 157.73 & 46.71 / 150.13 \\
Genie2 (w/o native KV) & 256/1 & $\times$ & $\times$ & 42.40 / 153.93 & 42.82 / 157.60 & 43.14 / 158.80 & 43.15 / 159.21 & 43.17 / 159.38 \\
eTorch-QNN & 256/1 & $\times$ & $\checkmark$ & \textbf{55.27 / 197.88} & \textbf{55.32 / 197.68} & \textbf{55.17 / 196.97} & \textbf{54.15 / 193.00} & \textbf{51.83 / 186.47} \\
\bottomrule
\end{tabularx}
\end{table*}

\subsubsection*{6.2.3 Multi-Capacity Candidate Switching for Decoding}

Even after aligned AV partitioning and two-query grouping, a single static graph compiled at $C=4096$ still executes QK, Softmax, and AV over all 4096 slots when the active sequence is much shorter. To reduce this wasted work without requiring dynamic shapes inside QNN, we pre-compile four complete single-token decode methods with graduated static attention lengths into one exported ExecuTorch program binary (\texttt{.pte}), using $L\in\{512, 1024, 2048, 4096\}$ for $C=4096$. All four methods share model weights within a single QNN context, adding only 13.43 MiB (0.93\%) to the CL4096 binary size. Before two-query grouping, each shorter graph slices only the first $L-1$ historical slots from the eight-head K/V cache inputs, appends the current token's K/V, and builds an $L$-length attention mask by concatenating the first $L-1$ prefix positions with the current-token slot at index $C-1$.

At runtime, the host runner inspects the current zero-based sequence position $p$, selects the smallest candidate satisfying $L \ge p + 1$, and executes only that single method once per step. Because all four methods keep an identical maximum-capacity persistent KV8 buffer interface, affine quantization encoding, and bound output addresses, crossing a length threshold switches only the invoked method name without rebuilding KV caches or reloading weights. Each shorter method drops only unused future slots rather than valid history, preserving the full active attention window across the generation trajectory.

\section*{7 Evaluation}

\subsection*{7.1 Experimental Setup}

We evaluate eTorch-QNN on the Qualcomm SA8797 automotive platform using two representative models: Qwen3-1.7B for GPTQ W4 text decoding and Qwen3.5-0.8B for FP8 image--text inference, along with multi-process concurrency across NPU cores. Throughout this section, CL denotes the maximum static context capacity of the exported computation graph; actual request input lengths and valid histories can be shorter than CL.

For Qwen3-1.7B, weights use symmetric four-bit GPTQ quantization in contiguous 128-weight groups along the input dimension, with FP16 Linear interfaces, KV8 persistent states, and batch size one. Prefill runs on native QNN. During decoding, all seven Linear projections per layer (with shared-input fusion for QKV and Gate/Up) run on our HVX LUT Linear kernel (Section 4), while QK, Softmax, and AV remain on native QNN with aligned AV partitioning, two-query grouping, and four-candidate switching ($\{512, 1024, 2048, 4096\}$ at CL4096). Let AR denote the auto-regressive invocation width (tokens processed per graph call). At CL4096, we compare against two Qualcomm Genie W4A16 baselines: \textbf{Genie1} (w/ native KV optimization, AR128 prefill and AR32 decoding, since native KV requires AR multiples of 32) and \textbf{Genie2} (w/o native KV optimization, AR256 prefill, AR1 decoding, and KV8 states). Decoding throughput depends only on the decoding graph, independent of prefill width (AR128 vs. AR256).

Qwen3-1.7B CL4096 benchmarks use a fixed 240-token prompt at temperature 0 and evaluate five output lengths: 128, 256, 512, 1024, and 2048 tokens. For each output length, we evaluate both single-process decoding (bound to NPU core 0) and four-process concurrent decoding (four independent replicas bound to cores 0--3). Each configuration runs three warmup passes followed by 20 measured runs with a clean device reboot between configurations, and throughput is computed as actual generated tokens divided by full decode time (tokens/s).

For Qwen3.5-0.8B image--text evaluation at CL512, we sample 20 requests from each of ChartQA~\cite{chartqa}, MMStar~\cite{mmstar}, OCRBench~\cite{ocrbench}, POPE~\cite{pope}, and RefCOCO~\cite{refcoco} (100 requests in total). Our FP8 configuration maps block-scaled E4M3 weights in text Linear layers to custom FP8 Linear operators (FP8 weights with FP16 inputs and outputs), and we compare it against native QNN FP16 Linear. We report per-dataset and average task accuracy, end-to-end (E2E) request time (from prompt input to final output), and decoding throughput in tokens/s.

\subsection*{7.2 Overall Framework Decoding Performance}

Table 2 compares Qwen3-1.7B decoding throughput at CL4096 across five generated output lengths (128 to 2048 tokens) for both single-process and four-process concurrent execution. Each numeric cell reports single-process / four-process aggregate throughput in tokens/s.

In single-process decoding at CL4096, eTorch-QNN reaches 51.83--55.32 tokens/s across 128--2048 generated tokens, outperforming Genie1 (w/ native KV) by 7.7\%--11.0\%. As generation grows longer, the gain over Genie1 widens monotonically from +7.7\% at 128 tokens to +11.0\% at 2048 tokens because graduated candidate switching and aligned attention rewrites contain static-graph overhead. Under the matched AR1 KV8 decoding setting, eTorch-QNN outperforms Genie2 (w/o native KV) by 20.1\%--30.4\%.

The margin over Genie1 widens further under four-process concurrency across NPU cores 0--3. eTorch-QNN reaches 186.47--197.88 tokens/s, scaling by 3.56$\times$--3.60$\times$ over single-process execution compared with 3.15$\times$--3.22$\times$ for Genie1. This yields a 21.5\%--24.2\% gain over Genie1 and a 17.0\%--28.6\% gain over Genie2. While Genie retains prefill throughput and time-to-first-token advantages, combining our HVX LUT kernel with long-context attention rewrites and four-candidate switching delivers consistent decoding speedups across both single-request and four-core concurrent workloads.

\subsection*{7.3 FP8 Multimodal Deployment}

Table 3 compares the FP8 and FP16 Linear configurations of Qwen3.5-0.8B across five image--text benchmarks. The FP8 configuration achieves higher decoding throughput and shorter end-to-end request time on all five datasets. Averaged across the five datasets, decoding throughput increases from 26.42 to 28.18 tokens/s (+6.7\%), and mean end-to-end time drops from 17.12 to 15.83 s ($-$7.5\%, saving 1.29 s).

\begin{table}[!tbp]
\centering
\caption{Qwen3.5-0.8B image--text inference at CL512 (20 requests per dataset, 100 requests in total). The Average row reports the mean across the five datasets; decoding throughput is in tokens/s, with best average latency and throughput in bold.}
\label{tab:3}
\small
\setlength{\tabcolsep}{2.5pt}
\renewcommand{\arraystretch}{1.10}
\begin{tabularx}{\linewidth}{>{\raggedright\arraybackslash}X c c c c c c}
\toprule
Dataset & \multicolumn{2}{c}{Accuracy (\%)} & \multicolumn{2}{c}{E2E time (s)} & \multicolumn{2}{c}{Throughput} \\
\cmidrule(lr){2-3}\cmidrule(lr){4-5}\cmidrule(lr){6-7}
 & \multicolumn{1}{c}{FP8} & \multicolumn{1}{c}{FP16} & \multicolumn{1}{c}{FP8} & \multicolumn{1}{c}{FP16} & \multicolumn{1}{c}{FP8} & \multicolumn{1}{c}{FP16} \\
\midrule
ChartQA & 70 & 70 & 15.06 & 16.33 & 28.10 & 26.33 \\
MMStar & 30 & 30 & 16.74 & 18.11 & 28.23 & 26.46 \\
OCRBench & 65 & 65 & 15.08 & 16.30 & 28.22 & 26.43 \\
POPE & 90 & 90 & 15.26 & 16.48 & 28.14 & 26.44 \\
RefCOCO & 75 & 70 & 17.01 & 18.38 & 28.20 & 26.43 \\
\midrule
Average & 66 & 65 & \textbf{15.83} & 17.12 & \textbf{28.18} & 26.42 \\
\bottomrule
\end{tabularx}
\end{table}

Task accuracy matches on four datasets and is five percentage points higher for FP8 on RefCOCO, yielding average accuracies of 66\% (FP8) versus 65\% (FP16). Block-scaled FP8 Linear thus improves both decoding speed and end-to-end latency at comparable multimodal accuracy.

\subsection*{7.4 Multi-Process Concurrent Inference Across NPU Cores}

Automotive terminals frequently serve concurrent inference tasks under shared memory and NPU resources. Complementing the same-model four-process scaling at CL4096 in Section 7.2 (Table 2), we evaluate 2:2 mixed-model concurrency across cores 0--3, with each process binding one replica to a dedicated core.

At CL4096, cores 0--1 each run an independent Qwen3-1.7B replica (W4A16 with KV8 states, 240 input tokens, 64 generated tokens), using the same optimized HVX kernel, long-context attention rewrites, and four-candidate switching as in Section 7.2. Simultaneously, cores 2--3 each run an independent Qwen3.5-0.8B replica (FP8 text Linear with FP16 activations, 47 input tokens, 64 generated tokens). Each configuration runs three warmup passes and 20 measured runs, with four-way decode overlap confirmed on every run. Between configurations, we compare eTorch-QNN against Genie1 (w/ native KV, AR128/AR32) and Genie2 (w/o native KV, AR256/AR1, KV8) for Qwen3-1.7B while keeping Qwen3.5-0.8B on our FP8 path, reporting mean aggregate decoding throughput per model (Table 4).

\begin{table}[!tbp]
\centering
\caption{Mixed-model (2:2) concurrent decoding on four NPU cores at CL4096 (tokens/s). Two Qwen3-1.7B replicas run on cores 0--1 and two Qwen3.5-0.8B replicas run on cores 2--3; throughput is aggregated per model. Qwen3.5-0.8B uses our FP8 path in all three configurations, and the best throughput per column is in bold.}
\label{tab:4}
\small
\setlength{\tabcolsep}{3pt}
\renewcommand{\arraystretch}{1.10}
\begin{tabularx}{\linewidth}{>{\raggedright\arraybackslash}X c c}
\toprule
Framework & \multicolumn{2}{c}{Aggregate throughput (tokens/s)} \\
\cmidrule(lr){2-3}
 & \shortstack[c]{Qwen3-1.7B\\($\times 2$)} & \shortstack[c]{Qwen3.5-0.8B\\($\times 2$)} \\
\midrule
Genie1 (w/ native KV) & 93.09 & 69.33 \\
Genie2 (w/o native KV) & 74.54 & 68.97 \\
eTorch-QNN & \textbf{102.42} & \textbf{69.98} \\
\bottomrule
\end{tabularx}
\end{table}

Under 2:2 mixed-model concurrency at CL4096, eTorch-QNN reaches 102.42 tokens/s across the two Qwen3-1.7B replicas, outperforming Genie1 (93.09 tokens/s) by 10.0\% and Genie2 (74.54 tokens/s) by 37.4\%. Meanwhile, the co-running Qwen3.5-0.8B replicas sustain consistent aggregate throughput across all three configurations (69.98 vs. 69.33 and 68.97 tokens/s). Both low-bit paths therefore execute concurrently across four NPU cores while preserving Qwen3-1.7B's long-context decoding advantage.

\section*{8 Discussion}

\textbf{Data reuse and hardware-unit matching.} eTorch-QNN aligns data-reuse scopes with Hexagon's compute units and graph scheduler. On the W4 path, projection fusion expands input sharing, while INT16 butterfly table construction, zero-spill groupwise restoration, and HTP-aligned cost registration keep all 8 HVX threads saturated under TCM prefetching. On the FP8 path, HVX handles activation layout and block scaling, while HMX runs continuous full-K matrix accumulation overlapped with double-buffered DMA weight loads. At the graph level, two-query grouping, aligned AV partitioning, and multi-capacity candidate switching trim static-attention overhead to match the active sequence position.

\textbf{Operator constraints and runtime reuse.} Each optimization operates under explicit shape and format constraints. W4 lookup targets contiguous 128-weight groups ($K$ a multiple of 256, $N$ a multiple of 128), while FP8 activation reuse follows 128$\times$128 scale blocks and DMA chunks under 128-alignment and TCM limits. At the graph level, two-query grouping relies on 2:1 GQA sharing with independent per-head Norm and RoPE, and aligned AV partitioning applies to single-token decoding graphs with both a historical prefix and tail. Four-candidate switching shares weights in one QNN context at 0.93\% binary overhead at CL4096, though each loaded candidate still allocates its own runtime method plan. Decoupling visual-prefix layouts and layer-specific state metadata from Linear weight formats lets both low-bit paths serve text and multimodal models through one runtime.

\textbf{Future work.} Beyond low-bit text decoding, eTorch-QNN's decoupled frontend and runtime interfaces already support multimodal model deployment and inference (such as Qwen3.5-0.8B and FP16 MiniCPM-V 4.6~\cite{minicpmv46}); extending low-bit kernels and static-graph optimizations to broader multimodal architectures and visual encoders is a natural next step. Future work will also combine compiler optimizations across projection fusion, tensor layouts, and attention tiling to improve data reuse between custom Linear operators and KV caches. We further plan to explore joint HVX and HMX execution within a single HTP core and multi-token decoding ($M > 1$) to raise arithmetic intensity beyond the single-core memory-bandwidth bottleneck discussed in Section 4.5, while native mutable KV cache updates and finer-grained cache access could reduce host-to-device copy overhead and runtime memory footprint at longer contexts.

\section*{9 Related Work}

\textbf{Quantized representations and deployment.} GPTQ~\cite{gptq} quantizes weights layer by layer using approximate second-order error compensation, AWQ~\cite{awq} uses activation-aware scaling to protect important channels, and SmoothQuant~\cite{smoothquant} shifts activation quantization difficulty onto weights. eTorch-QNN targets the deployment layer, importing offline GPTQ parameters and optimizing their on-device layout and kernel execution. Deployment frameworks such as TVM~\cite{tvm}, MNN~\cite{mnn}, MLC LLM~\cite{mlc_llm}, and ExecuTorch~\cite{executorch_qnn} map frontend models onto device kernels. Our work extends ExecuTorch's Qualcomm backend to support external compressed weight packing, zero-point alignment, contiguous group mappings, and fused projections.

\textbf{Compilation for Hexagon NPUs.} Hexagon-MLIR builds an MLIR-based compiler stack for Qualcomm NPUs. It converts PyTorch models and Triton kernels into Linalg and related intermediate representations (IR) via Torch-MLIR and Triton-to-Linalg before generating Hexagon code. Its optimizations cover operator fusion, TCM tiling, HVX vectorization, multi-threading, and double-buffered DMA~\cite{hexagon_mlir}. Unlike Hexagon-MLIR, which generates fused kernels from structured IR, eTorch-QNN coordinates custom LUT Linear and native QNN operators within ExecuTorch--QNN. Our design focuses on GPTQ parameter interpretation, microarchitecture- and scheduler-aware HVX lookup kernels, and static-graph dataflow rewrites.

\textbf{FP8 representation and execution.} Micikevicius et al. define the E4M3 and E5M2 FP8 formats and associated scaling strategies~\cite{fp8_formats}. We map E4M3 weight bytes and 128$\times$128 block scales onto HMX computation through activation-side scale migration, scaled-cache reuse, and continuous matrix accumulation, linking model parameters to hardware layouts while reducing intermediate transfers.

\textbf{Lookup and on-device systems.} LUT-GEMM formulates quantized matrix multiplication using lookup-table combinations, and T-MAC builds a CPU bit-serial lookup path that uses signed-table antisymmetry~\cite{lutgemm,tmac}. T-MAN brings unified lookup layouts and tiling to Qualcomm NPU prefill and decoding, including precomputation reuse across QKV and Up/Gate~\cite{tman}. Building on T-MAN, we fuse compatible projections and lookup stages, co-design INT16 butterfly table construction, zero-spill groupwise restoration, and HTP-aligned cost registration, and pair them with long-context static attention-graph optimizations. Other on-device LLM systems such as llm.npu~\cite{llmnpu} and PowerInfer-2~\cite{powerinfer2} accelerate inference through chunked NPU prefill execution and heterogeneous compute/storage scheduling. In contrast, we keep native QNN prefill and focus on lookup decoding and static attention computation.

\textbf{Attention and state.} FlashAttention~\cite{flashattention} reduces attention memory traffic via IO-aware tiling, PagedAttention~\cite{vllm} manages KV-cache allocation and sharing in serving systems, and KIVI~\cite{kivi} studies asymmetric low-bit KV-cache quantization. For static QNN graphs, we keep native Softmax and MatMul kernels and apply aligned AV partitioning, GQA~\cite{gqa} query grouping, and weight-sharing multi-capacity candidate switching to reduce graph overhead while preserving full valid attention scope and per-head normalization. For hybrid backbones such as Qwen3.5-0.8B~\cite{qwen35} with Gated DeltaNet~\cite{gateddelta} layers, layer-specific state interfaces manage KV, convolution, and recurrent states across image--text prefill and continued decoding.

\section*{10 Conclusion}

We present eTorch-QNN, an open and extendable low-bit LLM deployment framework built on ExecuTorch and QNN. Through reusable parameter-import, model-export, and custom-operator interfaces, it supports external quantized ecosystems including GPTQ W4 and GGUF FP8, while input and layer-specific state extensions serve diverse text and multimodal backbones. Our HVX lookup kernel, FP8 HMX path, and long-context static graph optimizations (aligned AV partitioning, two-query grouping, and multi-capacity candidate switching) deliver clear decoding gains on SA8797. At CL4096, Qwen3-1.7B outperforms Genie with and without native KV optimization by up to 11.0\% and 30.4\% in single-process decoding, and by up to 24.2\% and 28.6\% across four concurrent processes. For Qwen3.5-0.8B image--text inference, FP8 Linear raises decoding throughput by 6.7\% over native QNN FP16; under 2:2 mixed-model concurrency at CL4096, aggregate Qwen3-1.7B throughput exceeds Genie with and without native KV optimization by 10.0\% and 37.4\%, respectively. Decoupling frontend integration from low-bit execution unifies multi-ecosystem deployment, fast decoding, and concurrent multi-task inference in a single workflow.

\FloatBarrier
\begingroup
\small
\let\oldbibitem\bibitem\renewcommand\bibitem{\vspace{-2pt}\oldbibitem}
\bibliographystyle{unsrt}
\bibliography{references}
\endgroup
\balancefinalpage
\end{document}